\documentclass[manuscript]{acmart}

\setcopyright{none}
\renewcommand\footnotetextcopyrightpermission[1]{}
\usepackage{booktabs}
\usepackage{tabularx}
\usepackage{array}
\usepackage{enumitem}
\usepackage{tikz}
\usetikzlibrary{arrows.meta,positioning,fit,shapes.geometric}
\usepackage{microtype}
\usepackage{ragged2e}
\usepackage{graphicx}
\usepackage{multirow}
\usepackage{pifont}

\newcolumntype{Y}{>{\RaggedRight\arraybackslash}X}

\title{Making Participation Consequential: A Longitudinal Case Study of Traceable Responsible-AI Governance in a Mobility SME}

\author{Gerasimos Arvanitis}
\email{arvanitis@avisense.ai}
\affiliation{%
  \institution{AviSense.ai}
  \country{Greece}
}

\author{Adessa Zadia}
\email{adessa@intermediakt.org}
\affiliation{%
  \institution{InterMediaKT NFP}
  \country{Greece}
}

\author{Panagiotis Antonopoulos}
\email{panos@intermediakt.org}
\affiliation{%
  \institution{InterMediaKT NFP}
  \country{Greece}
}

\begin{abstract}
Responsible-AI programs often produce principles without demonstrating how those principles alter engineering practice or how their organizational uptake should be evaluated. We report a longitudinal design case study of an Open and Responsible Research and Innovation (ORRI) intervention in an AI-enabled mobility Small and Medium-sized Enterprise (SME). The evidence base combines seven participatory workshops (146 workshop participations), two expert interviews, a developer-facing responsible-design intervention with six engineers, governance and change records, and an 18-indicator evaluation framework. Across stakeholder groups, recurring requirements concerned meaningful human control, visible system state, user-configurable information, uncertainty-aware Augmented Reality (AR), data minimization, inclusive perception, and protection against notification overload. These concerns were translated into seven ORRI principles, an Ethics and Safety Charter, explicit red-line thresholds, a seven-stage lifecycle, modular developer checks, and evidence records. In a paired 10-item developer self-assessment, all six participants improved: the mean score increased from 3.05/5 to 4.22/5 (+1.17), with the largest gain in recognizing when an issue should trigger an ethical red line (1.67 to 4.00). User-trust measurements remained low and largely stable across deliberative activities, supporting a calibration rather than trust-maximization objective. The contribution is a traceable evidence architecture linking participation, engineering constraints, developer learning, and organizational evaluation while making unresolved evidence visible rather than converting it into premature impact claims.
\end{abstract}



\begin{document}
\maketitle

\section{Introduction}
Artificial Intelligence (AI) in mobility increasingly mediates what drivers and operators perceive, which hazards are prioritized, and when warnings are issued. Human-in-the-loop Advanced Driver-Assistance Systems (ADAS), driver-monitoring functions, risk-prediction modules, and AR interfaces may not directly control a vehicle, yet they can materially shape safety-relevant judgment. A warning can induce over-reliance; an adaptive interface can silently suppress information; a driver-monitoring feature can become a scoring mechanism; and a visually persuasive AR marker can make an inference appear to be an observed fact. These are sociotechnical design problems rather than model-performance problems alone. A substantial literature has documented convergence around principles such as transparency, fairness, privacy, responsibility, and non-maleficence \cite{jobin2019landscape}. The persistent problem is translation from principles to development practice \cite{morley2020what,hagendorff2020ethics,morley2021service}. Checklists, model cards, datasheets, internal audits, and responsible-design guidelines provide scaffolding \cite{madaio2020checklists,mitchell2019modelcards,gebru2021datasheets,raji2020accountability,metcalf2021impact}, but tools alone do not allocate authority, resolve organizational tensions, or show whether stakeholder input changes a system \cite{rakova2021reality,metcalf2019owning,sloane2020participation}. The problem is acute for SMEs, where governance must be rigorous enough to create accountability but proportionate enough to survive product pressure and limited staffing. This paper reports a longitudinal design case study in which a European deep-tech SME and a participatory-innovation organization developed and operationalized an ORRI framework for AI-enabled mobility. ORRI builds on responsible-innovation traditions emphasizing anticipation, inclusion, reflexivity, and responsiveness \cite{owen2012rri,stilgoe2013framework}. The intervention progressed through four linked layers: stakeholder deliberation, internal governance, developer practice, and evaluation. This longitudinal view lets us move beyond an earlier formative description of the framework and examine initial evidence of developer learning, traceable design changes, and organizational measurement.

The contribution of this paper is as follows 1) An empirically grounded set of mobility-specific responsible-AI concerns. 2) A traceability method linking stakeholder statements to requirements, lifecycle gates, red lines, and evidence records. 3) A modular developer toolkit evaluated through paired pre/post responses from six engineers. 4) An evaluation architecture that combines quantitative and qualitative indicators while explicitly retaining missing and inconsistent evidence. 

\section{Related Work and Research Gap}
\subsection{From principles to organizational enactment}
Responsible-AI guidance converges around transparency, fairness, privacy, accountability, and human oversight \cite{jobin2019landscape}. The long-standing challenge is operationalization: principles need roles, routines, evidence, and authority to affect product decisions \cite{morley2020what,hagendorff2020ethics,rakova2021reality}. Checklists, model cards, datasheets, internal audits, and impact assessments can make assumptions visible \cite{madaio2020checklists,mitchell2019modelcards,gebru2021datasheets,raji2020accountability,metcalf2021impact}, but the presence of artifacts does not establish that an organization can act on them. Ruster and Davis argue that the familiar ``gap-bridge'' framing can itself obscure the situated organizational relations through which responsible-AI principles and practices are constituted \cite{ruster2025gaps}. Our contribution is not another claim that a toolkit ``bridges'' a universal gap. We study a bounded organizational translation process and ask which decisions, omissions, and evidence states become visible when responsibility is embedded into a development workflow.

\subsection{Participation as input versus participation as governance}
Participatory-AI work emphasizes that participation ranges from one-off consultation to sustained forms of shared agenda setting and decision making \cite{delgado2023participatory,sloane2020participation}. Kallina et al. show a specific disconnect in commercial settings: stakeholder involvement is widespread, but its purposes and incentives often diverge from the benefits that responsible-AI guidance attributes to participation \cite{kallina2025stakeholder}. This motivates an evidentiary test stronger than ``stakeholders were engaged'': can the organization show how a concern was interpreted, whether it changed a control, and why a recommendation was not adopted? We call this \emph{decision-linked traceability}. It does not assume that stakeholder requests should mechanically determine technical design, nor that participation eliminates organizational power asymmetries. It requires the organization to expose its translation and disposition decisions so that participation can be inspected rather than invoked rhetorically.

\subsection{Evaluation, maturity, and appropriate reliance}
Responsible-AI maturity models provide useful descriptions of organizational capabilities, including governance, risk management, monitoring, and operational controls \cite{reuel2025maturity}. Yet maturity or readiness scores can also create a false sense of comparability if heterogeneous forms of evidence are compressed into a single number. We therefore distinguish \emph{evidence completion} from maturity and responsibility: an organization can document whether a predefined record exists without claiming that a percentage represents ethical quality. A similar issue arises with trust. Human-factors research distinguishes appropriate reliance from maximal trust \cite{lee2004trust,parasuraman1997automation,endsley2017autonomy}. For AR interfaces, visual salience and spatial registration may make inferred information appear more certain than it is \cite{gabbard2019arhud}. 

\subsection{The principles-to-practice gap}
Ethics guidelines have proliferated, but convergence in terminology has not produced convergence in implementation \cite{jobin2019landscape}. Morley et al. characterize the central challenge as moving from the ``what'' of principles to the ``how'' of practices \cite{morley2020what}. Hagendorff similarly observes that many guidelines lack mechanisms that change incentives, professional routines, or system architecture \cite{hagendorff2020ethics}. Operational tools can fail in two opposite ways: they may be so flexible that they permit ethics washing, or so rigid that they become insensitive to context \cite{morley2021service}. Responsible AI therefore requires more than a list of values. It requires assigned responsibilities, decision rights, evidence, escalation pathways, and opportunities to revise a system in response to new information. The responsible-innovation literature provides a complementary process orientation: anticipation, reflexivity, inclusion, and responsiveness shift attention from static compliance toward how innovation trajectories are opened to societal scrutiny and change \cite{stilgoe2013framework}. Our framework brings this process orientation into a product-development lifecycle.

\subsection{Organizational accountability and responsible-AI tools}
Practitioner studies show that responsible-AI work is constrained by unclear ownership, limited authority, fragmented knowledge, and weak integration with established product workflows \cite{holstein2019improving,rakova2021reality}. Metcalf et al. show that the organizational language of ``ownership'' can both allocate responsibility and obscure its distribution across teams and hierarchies \cite{metcalf2019owning}. User eXperience (UX) and design professionals similarly act as translators between technical, organizational, and user-facing domains \cite{wang2023designing}. Documentation and review artifacts can help. Internal algorithmic auditing embeds review across the development lifecycle \cite{raji2020accountability}; model cards and datasheets make assumptions and limitations inspectable \cite{mitchell2019modelcards,gebru2021datasheets}; and co-designed checklists can create shared prompts for organizational reflection \cite{madaio2020checklists}. Yet audit tooling alone does not constitute an accountability infrastructure: practitioners also need support for harms discovery, escalation, advocacy, and corrective action \cite{ojewale2024audit}. In this research, we treat checklists as one layer within a governance system that also defines authority, gates, prohibited practices, and evidence retention.

\subsection{Participation, translation, and trust calibration}
Participation is increasingly invoked in AI design, but participatory methods vary in the agency they grant affected people \cite{delgado2023participatory}. Sloane et al. warn against using participation as a legitimacy device without changing underlying decision structures \cite{sloane2020participation}. Impact assessments likewise depend on how harms are co-constructed and whose expertise counts \cite{metcalf2021impact}. Participation becomes consequential when inputs are linked to decisions and when non-adoption is visible and justified. Mobility adds a second translation problem: calibrated reliance. Human-factors research distinguishes appropriate trust from maximal trust \cite{lee2004trust}. Automation can create over-reliance, disuse, or loss of situation awareness when system boundaries are not legible \cite{parasuraman1997automation,endsley2017autonomy}. AR head-up interfaces intensify this problem because visual salience and spatial alignment may make inferred content epistemically persuasive \cite{gabbard2019arhud}. In this work, we evaluate trust as a calibration problem, not as an outcome to maximize.

\section{Research Design}
\subsection{Embedded longitudinal case}
The study is an embedded longitudinal intervention case. The case organization is a small European deep-tech SME developing AI perception, multimodal sensing, Human-Machine Interface (HMI), and AR/XR systems for mobility and safety-relevant settings. A partner organization with expertise in participatory innovation and civil-society engagement led or supported stakeholder activities. Members of the research team were directly involved in designing and implementing the organizational intervention; the study is therefore not an independent audit. This embeddedness provides access to design decisions and artifacts but creates risks of confirmation bias and favorable interpretation, which we address through explicit evidence classes, conservative claims, and retained negative/incomplete results.

The intervention unfolded across six linked activities: 1) technical and ethical mapping of human--AI interaction, 2) participatory deliberation, 3) future-oriented scenario work, 4) an internal ORRI governance strategy and Ethics \& Safety Charter, 5) a developer-facing Responsible Design Toolkit, and 6) an Evaluation Toolkit and KPI register. 

\subsection{Evidence corpus and evidence classes}
Table~\ref{tab:corpus} separates empirical observations from intervention artifacts and analytic demonstrations. This distinction is important because an artifact created by the project is evidence that a governance mechanism was designed, not independent evidence that the mechanism is effective. The first participatory series comprised four scenario-based workshops: 11 technical/IT/multimedia professionals, 16 members of the general public, 40 students/teachers, and 14 civil-society/youth participants (81 workshop participations), plus two expert interviews. A second scenario series comprised 65 workshop participations across three sessions and reported representation from 14 countries. Totals are \emph{participations/contacts}, not verified unique individuals across the entire project. Unverified digital-panel figures are excluded from quantitative totals.

\begin{table}[t]
\caption{Evidence corpus and the claims each class can support.}
\label{tab:corpus}
\small
\begin{tabularx}{\textwidth}{@{}p{3.0cm}p{2.5cm}Yp{3.6cm}@{}}
\toprule
\textbf{Evidence class} & \textbf{Scope} & \textbf{Material} & \textbf{Permitted analytic claim} \\
\midrule
Participatory evidence & 146 workshop participations + 2 expert interviews & Seven workshops across technical/professional, public, youth/education, civil-society, and international scenario groups & Recurring concerns and conditions of acceptance; not representative prevalence \\
Developer evidence & 6 developers, 10 paired items & Same-item pre/post 1--5 self-assessment using stable anonymous codes & Change in self-reported capability; not causal behavior change \\
Intervention artifacts & Governance framework, Charter, red lines, developer modules, change/evidence logs & Organizational records created during the intervention & What controls and decision structures were designed and revised \\
Analytic demonstration & One occlusion-aware AR use case & Structured walkthrough of how controls apply to a safety-relevant feature & Process coverage and unresolved questions; not field validation or safety evidence \\
Uptake evidence & Organizational evidence register + external/policy records & Documentary evidence available at cutoff & Which organizational mechanisms are documented, provisional, or missing; not a responsibility or maturity score \\
\bottomrule
\end{tabularx}
\end{table}

\subsection{Structured concern synthesis}
\begin{figure}[t]
\centering
\begin{tikzpicture}[
  node distance=4.5mm,
  box/.style={draw, rounded corners, align=center, minimum height=9mm, text width=2.55cm, font=\scriptsize},
  arrow/.style={-{Latex[length=1.8mm]}, thick}
]
\node[box] (src) {Evidence source\\workshop, interview, test};
\node[box, right=of src] (conc) {Concern unit\\risk, need, red line};
\node[box, right=of conc] (disp) {Disposition\\accept, partial, reject + reason};
\node[box, below=8mm of disp] (ctrl) {Control / decision\\rule, gate, checklist, redesign};
\node[box, left=of ctrl] (ev) {Evidence status\\complete, open, unresolved};
\node[box, left=of ev] (kpi) {Evaluation measure\\descriptive or diagnostic};
\draw[arrow] (src) -- (conc);
\draw[arrow] (conc) -- (disp);
\draw[arrow] (disp) -- (ctrl);
\draw[arrow] (ctrl) -- (ev);
\draw[arrow] (ev) -- (kpi);
\end{tikzpicture}
\caption{Decision-linked traceability mechanism. Participation becomes inspectable when concern, organizational disposition, control, evidence status, and evaluation remain linked.}
\Description{A six-step process from evidence source to concern unit, disposition, control or decision, evidence status, and evaluation measure.}
\label{fig:trace}
\end{figure}
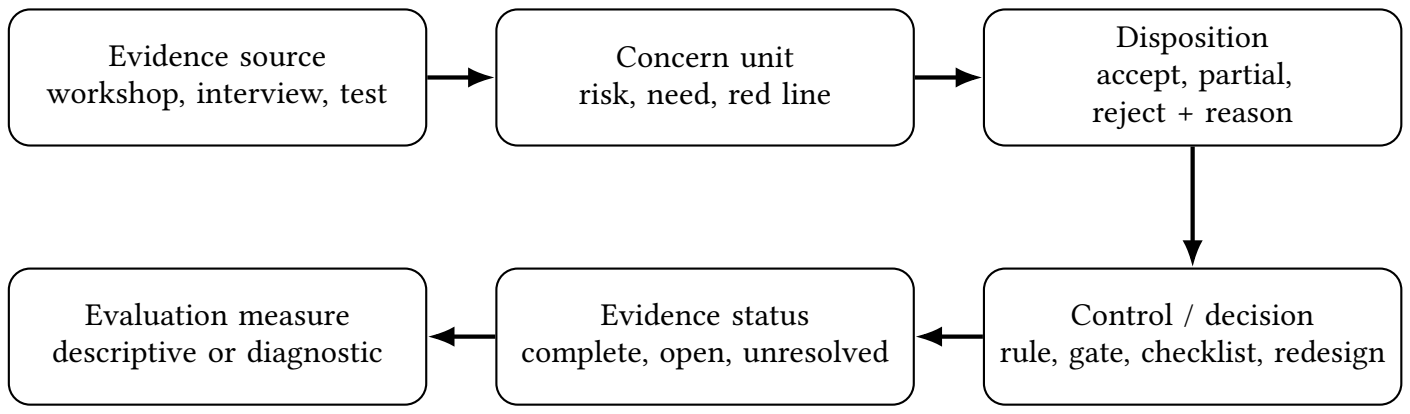

The analysis unit for the participatory material was a documented \emph{concern unit}: a reported requirement, red line, risk, or acceptance condition that could plausibly affect system design or governance. The source material consists primarily of structured workshop reports and facilitator summaries rather than verbatim transcripts. We therefore used a constrained synthesis rather than discourse analysis. The synthesis proceeded in four stages. First, concern units were organized using a deductive scaffold derived from the intervention's ORRI dimensions: human agency, explainability, fairness, privacy, accountability, inclusiveness, and responsiveness. Second, mobility-specific subthemes were retained when they did not fit generic principle labels, including notification overload, AR false certainty, degraded-state communication, driver scoring, and secondary-use concerns. Third, semantically related concern units were collapsed into six cross-source design tensions used in the results. Fourth, each tension was followed through the organizational translation chain shown in Figure~\ref{fig:trace}. We do not report theme frequencies because the available records do not support reliable frequency analysis. Cross-group recurrence is used as triangulation, not as statistical prevalence. Complete transcripts and independent double-coding were not available; accordingly, the final submission should treat the thematic synthesis as a structured requirements/governance analysis rather than a conventional qualitative coding study.

\subsection{Developer intervention and paired evaluation}
The developer toolkit begins with a short ORRI screening and activates only modules relevant to the feature under review. Modules cover data/dataset bias, behavioral or biometric processing, model fairness, unintended consequences, explainability, inclusive AR-based HMIs, human control and fallback, edge cases, change logging, stakeholder traceability, and red-line escalation. The risk-based design was intended to make review proportionate to feature sensitivity rather than require the full process for every development task.

Six developers completed the same 10-item self-assessment before and after using the toolkit. Items assessed confidence in identifying broader ethical/societal risk, dataset bias, disproportionate behavioral/biometric processing, explainability gaps, misleading AR certainty, human-control needs, edge cases, red-line escalation, documentation, and translation of stakeholder input into engineering requirements. We report participant means, item means, and the proportion with positive paired change. The project predefined a target of at least 80\% of participating developers reporting increased awareness/confidence. Given $n=6$, self-report measurement, and the absence of a control condition, we use the paired results descriptively and do not interpret statistical significance as evidence of behavioral effectiveness.

\section{Results}
\subsection{Six recurring tensions were more actionable than generic principles}
The structured synthesis yielded six recurring design tensions. Their value was not that they created a new ethics taxonomy; it was that each tension could be linked to a system or governance decision.
\begin{table}[t]
\caption{Recurring stakeholder tensions and their operational implications.}
\label{tab:tensions}
\small
\begin{tabularx}{\textwidth}{@{}p{3.8cm}Yp{4.4cm}@{}}
\toprule
\textbf{Design tension} & \textbf{Observed concern} & \textbf{Operational implication} \\
\midrule
Human control vs. automation & AI should assist rather than silently replace judgment; users should be informed and able to disengage & Visible system state, explicit assistance modes, accessible override; hidden/delayed override treated as escalation condition \\
Information sufficiency vs. overload & More information is not always safer; users differ in what they can process & Prioritized alerts, configurable information level, limited concurrent AR cues, cognitive-load review \\
Visual salience vs. epistemic uncertainty & AR overlays can make inferred or sensor-limited content appear observed and certain & Distinguish detected/inferred/predicted states; visible degraded state; uncertainty-aware non-photorealistic rendering \\
Average performance vs. inclusion & Errors may concentrate on children, wheelchair users, abilities, demographics, or environmental conditions & Slice-based review, vulnerable-road-user scenarios, alternative modalities, accessibility checks \\
Personalization vs. surveillance/purpose creep & Behavioral/biometric information can support users but also become scoring, tracking, or secondary-use infrastructure & Purpose limitation, minimal retention, secondary-use review, prohibition on punitive logging \\
Utility vs. conditional acceptance & Participants often accepted AI only when safeguards, opt-out, transparency, and meaningful consent were present & Treat acceptability as conditional evidence; separate trust, understanding, control, and acceptance \\
\bottomrule
\end{tabularx}
\end{table}
Human control was the clearest boundary. Technical participants required notification before material action; general-public participants framed AI as auxiliary and insisted that the driver retain control; civil-society participants demanded manual settings; experts emphasized suggestion rather than autonomous action except in constrained cases. This concern did not translate merely into a principle of ``human agency.'' It became a visible-override requirement and a red-line condition for hidden, delayed, or inaccessible disengagement. The same translation mattered for information presentation. Technical participants objected to displaying all AR elements simultaneously; general-public participants wanted user control over information quantity; youth/education participants raised notification fatigue; and civil-society participants treated cognitive overload as a safety risk. The resulting control was not simply ``be explainable,'' but \emph{selective intelligibility}: explanations and alerts must be understandable while remaining prioritized and configurable.

\subsection{Decision-linked traceability changed what counted as implementation}
The intervention required every material concern to have a disposition and a downstream control or documented reason for non-adoption. Table~\ref{tab:microtrace} shows representative micro-traces. This created a stricter evidentiary standard than statements such as ``stakeholder feedback informed the toolkit.'' A concern counted as operationalized only when the chain reached a rule, gate, checklist, redesign, or explicit unresolved state.

\begin{table}[t]
\caption{Representative micro-traces from stakeholder evidence to organizational control.}
\label{tab:microtrace}
\small
\begin{tabularx}{\textwidth}{@{}p{3.2cm}p{3.2cm}Yp{3.5cm}@{}}
\toprule
\textbf{Concern} & \textbf{Disposition} & \textbf{Control introduced} & \textbf{Evidence / evaluation status} \\
\midrule
Realistic AR can create overconfidence & Accepted as safety/trust concern & Require visible uncertainty/degraded state and distinguish inferred from observed information & Control specified; field-effect evidence not established \\
Absence of a warning may be read as absence of a hazard & Accepted during toolkit refinement & Add explicit false-negative trust-calibration question and limitation language & Developer prompt added; technical outcome validation open \\
Different users cannot process the same information load & Accepted & User-configurable information, prioritization, alternative modalities, cognitive-load check & Review fields present; standardized pilot measure defined \\
Behavioral data may be repurposed as surveillance & Accepted & Secondary-use/surveillance-perception review; minimal retention; non-punitive logging & Governance control documented; compliance not inferred \\
Stakeholder concern persists after technical pass & Accepted as governance issue & Socio-technical escalation even when technical criteria pass & Escalation rule present; formal committee operation not fully evidenced at cutoff \\
\bottomrule
\end{tabularx}
\end{table}

Operationalization also exposed omissions in the first developer-tool design. The tool was revised to make false-negative trust calibration explicit; strengthen alternative modalities and accessibility; record feedback disposition; add a secondary-use/surveillance check; introduce a module-selection map; and require socio-technical escalation when a material stakeholder concern remains after a technical pass. These revisions are evidence of design iteration, not independent proof that the resulting controls are effective.

\subsection{Developer results suggest governance-specific learning, not only ethics vocabulary}
All six developers increased their overall self-assessment mean after using the toolkit (Table~\ref{tab:dev}). The group mean increased from 3.05/5 to 4.22/5, a mean paired change of +1.17. The predefined positive-change target was exceeded: 6/6 developers improved.
\begin{table}[t]
\caption{Paired developer self-assessment results (1--5 scale).}
\label{tab:dev}
\small
\begin{tabular}{@{}lrrrr@{}}
\toprule
\textbf{Developer} & \textbf{Pre} & \textbf{Post} & \textbf{$\Delta$} & \textbf{Positive change} \\
\midrule
D1 & 3.40 & 4.40 & +1.00 & yes \\
D2 & 2.10 & 3.80 & +1.70 & yes \\
D3 & 3.40 & 4.40 & +1.00 & yes \\
D4 & 3.10 & 4.30 & +1.20 & yes \\
D5 & 3.00 & 4.10 & +1.10 & yes \\
D6 & 3.30 & 4.30 & +1.00 & yes \\
\midrule
Mean & 3.05 & 4.22 & +1.17 & 6/6 \\
\bottomrule
\end{tabular}
\end{table}
The item-level pattern is more informative than the overall increase. The largest gain concerned recognizing when an issue should trigger an ethical red line (1.67 to 4.00, +2.33). Translating stakeholder feedback into engineering requirements increased from 3.00 to 4.33 (+1.33). By contrast, identifying technical edge cases began from the highest baseline (4.00) and increased to 4.67 (+0.67). The intervention therefore appears to have changed self-reported capability most where ordinary engineering practice was least sufficient: deciding when a technically plausible issue should become a governance issue, and converting non-technical stakeholder input into implementable requirements.

This result remains bounded. The assessment measured perceived capability immediately around the intervention, not long-term behavior. All participants worked in the same SME, the intervention was not blinded, and developers knew the purpose of the exercise. The evidence supports a change in self-reported capability and a plausible mechanism; it does not establish that later product decisions became more responsible.

\subsection{An AR demonstration exposed the difference between technical pass and sociotechnical clearance}
We exercised the framework on an occlusion-aware AR scenario in which infrastructure or vehicle sensing can infer a road user hidden behind an occluder and present a spatial warning. This was an analytic demonstration of the governance workflow, not a field trial. The exercise surfaced risks that ordinary detection metrics do not capture directly: visually induced false certainty, false-positive reaction, complacency after missed detections, overload from multiple overlays, sensitive-data retention, and unequal performance across vulnerable road users or conditions.

The resulting control set included symbolic or uncertainty-aware rendering for inferred hazards, visible degraded-state communication, limitation language so that ``no cue'' is not read as ``no hazard,'' prioritized overlays, accessible reduction/dismiss controls, minimal non-punitive logging, and explicit edge-case review. Crucially, the evidence state remained open where technical verification was not available. The framework therefore did not output ``ethically approved''; it output a set of specified controls plus unresolved verification obligations. This distinction is central to RQ2: governance-specific learning appears when a system can remain blocked or conditional despite apparently adequate technical progress.

\subsection{Organizational evidence was strongest at artifact level and weakest at authority and uptake}
At the cutoff, the governance framework, Ethics \& Safety Charter, developer toolkit, evaluation architecture, and periodic-review logic were documented. Developer pre/post evidence was also available. By contrast, formal evidence that governance roles and committee authority were operating in routine product decisions was not sufficiently established for this paper, and no confirmed external adoption or policy-influence event was counted.

This asymmetry matters. Artifact completion and organizational institutionalization are different constructs. A toolkit can be content-complete while the authority to delay, redesign, or reject a feature remains provisional. We therefore avoid a consolidated institutionalization percentage in the paper: combining design artifacts, dry-run records, and operational evidence would create a precision that the source material cannot support. The evaluation architecture retains these states separately---specified, evidenced, open, or not observed.

Trust evidence displayed the same refusal to manufacture a success metric. In one general-public workshop, average trust moved from 3.0/10 to 3.3/10. In a later international session, trust in AI to make fair decisions moved from 2.8/5 to 2.9/5. The scales and questions differ, so we do not pool them. The substantive result is that deliberation generated conditions for justified reliance without producing large increases in trust. That is compatible with calibrated skepticism rather than a failed intervention.

\section{Evaluation Results and Evidence Architecture}
\subsection{Why the evaluation is multidimensional}
A single responsible-AI score would obscure important differences. The evaluation framework therefore uses four dimensions. Inclusiveness asks who was represented and whether feedback changed design. Developer practice asks whether screening, triggered modules, corrective actions, and learning are evidenced. User perception distinguishes understanding, control, trust calibration, and conditional acceptance. Institutional/policy uptake separates internal evidence completion, external reuse, readiness, and actual influence.

The 18-indicator register functions as a diagnostic map rather than a certification scheme. Some indicators have explicit targets, such as the developer positive-change target. Others are interpretation-only because higher is not always better (trust), because the evidence is qualitative (perceived control), or because a score is useful only as an internal completion check (institutionalization evidence).

\subsection{Current evidence snapshot}
Table~\ref{tab:kpi} summarizes the current evidence. The participatory evidence spans five stakeholder categories and 148 confirmed engagement contacts across the two workshop programs and expert interviews; this total excludes unverified digital-panel figures and does not claim unique individuals. The later series included participants from 14 countries. The current change log records six of six review items as dispositioned, providing a 100\% feedback-integration result for that bounded log. Developer practice shows the strongest measured outcome: 6/6 improved, and the one worked high-sensitivity feature had a completed screening and triggered toolkit modules. However, formal technical verification of all corrective actions was not documented at the cutoff, so the corrective-action closure KPI remains pending rather than being inferred from the existence of proposed mitigations. For organizational uptake, six of eight predefined evidence categories were documented (75\%). The missing categories concern formal role/adoption evidence and documented operation of the internal review committee. Policy readiness was 3/5 because stakeholder evidence, actionable recommendations, and engineering traceability were present, while a finalized policy brief and documented external policy engagement were not. No confirmed external adoption or policy-influence event was counted.

\begin{table}[t]
\caption{Current evaluation snapshot at the manuscript data cutoff.}
\label{tab:kpi}
\small
\begin{tabularx}{\textwidth}{@{}p{3.6cm}p{3.6cm}Y@{}}
\toprule
\textbf{Dimension} & \textbf{Observed evidence} & \textbf{Interpretation} \\
\midrule
Inclusiveness & 5 stakeholder categories; 148 confirmed contacts excluding unverified digital-panel data; 14 countries in later series & Broad engagement evidence, with participant-count and source-metadata flags retained \\
Developer practice & 6/6 improved; mean 3.05 to 4.22; worked-case screening/module completion recorded & Predefined awareness/confidence target achieved; behavior change not established \\
User perception & Low/stable source-specific trust; qualitative convergence on control and conditional acceptance & Use trust calibration, not trust maximization; measures not pooled \\
Institutionalization & 6/8 evidence categories documented (75\%) & Evidence-completion metric, not organizational-responsibility score \\
Policy/external uptake & readiness 3/5; 0 confirmed external adoption; 0 confirmed policy-influence events & Closing-phase evidence remains incomplete \\
\bottomrule
\end{tabularx}
\end{table}

\subsection{Worked application: occlusion-aware AR}
The framework was applied to an occlusion-aware AR feature that uses infrastructure or vehicle sensing to infer a road user behind an occluding object and present a spatial warning. The review identified risks that ordinary performance metrics do not capture directly: false certainty, reaction to false positives, missed-detection complacency, cognitive overload, sensitive-data retention, and unequal performance across vulnerable road users and environmental conditions.

The resulting safeguards included abstract or symbolic rendering for inferred hazards, visible uncertainty/degraded-state communication, explicit limitation language so that no cue is not interpreted as no hazard, prioritized overlays, accessible reduction/dismiss controls, minimal and non-punitive logging, and required edge-case coverage. The important evaluation result is not that the feature was ``ethically approved.'' Rather, the evidence system records what is complete and what remains unresolved. Screening and relevant toolkit-module completion were recorded, while technical corrective-action verification remained open at the data cutoff. This is precisely the behavior expected from a governance framework intended to resist premature green-lighting.

\subsection{Regulatory and standards orientation}
The framework was mapped at a high level to the EU AI Act, GDPR, NIST AI Risk Management Framework, and ISO 21448 \cite{euaiact2024,gdpr2016,nist2023airmf,iso21448}. The EU AI Act emphasizes lifecycle risk management, transparency, human oversight, robustness, and data governance. GDPR principles of purpose limitation, data minimization, storage limitation, and data protection by design inform the privacy rules. ISO 21448 is relevant where complex sensing and perception can create unreasonable risk through performance insufficiencies.
This mapping is an orientation mechanism rather than a compliance claim. Legal classification depends on intended purpose, system role, and deployment context. ORRI review does not replace a data-protection impact assessment, safety case, cybersecurity assessment, or conformity assessment. Its purpose is earlier discovery and documentation of questions those formal processes may later require.

\section{Discussion}
\subsection{Proposition 1: participation becomes consequential through disposition and decision linkage}
The first proposition is that stakeholder participation affects governance only when the organization must expose what it did with the input. In this case, participation became consequential through three linked requirements: a concern had to be recorded, assigned an organizational disposition, and linked to a control or explicit unresolved state. This moves beyond both ``participation happened'' and ``stakeholders informed design.'' It also answers a limitation identified in commercial stakeholder-involvement research: participation can serve product goals without creating responsible-AI oversight \cite{kallina2025stakeholder}. Decision-linked traceability does not redistribute all authority to participants. The organization still frames scenarios, interprets evidence, and controls implementation. The contribution is narrower: interpretation becomes inspectable. Non-adoption becomes something that can require justification, and future reviewers can trace a control back to the concern that motivated it. This is a governance mechanism, not a claim of participatory equality.

\subsection{Proposition 2: lightweight governance requires selective depth plus non-negotiable escalation}
The second proposition is that proportionality in SMEs should not mean ``do less ethics.'' It should mean applying depth selectively. A short screening can route a low-sensitivity feature through a small number of modules, while red-line conditions force deeper review when human control, privacy, fairness, or public acceptability is materially implicated. The module-selection map reduces burden; escalation rules preserve authority where routine engineering trade-offs are insufficient. This distinction helps reconcile two common failure modes. Heavyweight governance may be abandoned under product pressure, whereas purely voluntary checklists may be completed without consequence. The case suggests an intermediate design: minimize routine friction but make some conditions non-negotiable. The unresolved organizational question is authority. A red line has little force if no role can delay a release. The missing formal role/committee evidence is therefore analytically important rather than merely administrative.

\subsection{Proposition 3: responsible-AI evaluation should preserve heterogeneity and incompleteness}
The third proposition is methodological. Responsible-AI evaluation should not force every evidence type into a single success score. Trust, understanding, stakeholder breadth, developer adherence, institutionalization records, and external uptake answer different questions. Combining them can hide epistemic differences and create incentives to optimize the dashboard rather than the governance process. The case uses three countermeasures. First, non-comparable trust scales remain separate. Second, organizational evidence is reported by status rather than compressed into a maturity-like percentage when source classes are not equivalent. Third, missing adoption or influence evidence remains unobserved rather than being inferred from plans. This approach is less tidy than an overall maturity index, but it provides a stronger audit trail for claims. Maturity models remain valuable for organizational benchmarking \cite{reuel2025maturity}; our narrower claim is that within-case governance evaluation benefits from retaining the distinction between what is designed, what is documented, what is observed, and what remains unknown.

\subsection{Implications for responsible-AI research and practice}
For research, the case suggests that the object of study should often be the \emph{translation process} rather than the ethics artifact. A toolkit can be evaluated by asking which concerns it makes actionable, which decisions it constrains, which evidence it retains, and where authority remains absent. This shifts attention from artifact completeness to organizational mechanism. For practitioners, the traceability chain provides a compact design heuristic: do not collect stakeholder input unless there is a defined route for disposition; do not create red lines without decision authority; do not create KPIs that cannot reveal unresolved work; and do not interpret a technically successful test as sociotechnical clearance. These implications are especially relevant to small firms, where responsible-AI functions are often distributed across existing engineering and management roles rather than staffed as independent teams.

\subsection{Limitations and threats to validity}
The study has substantial limitations. It is a single organizational case and supports analytic propositions rather than statistical generalization. Participation was convenience-based and does not represent drivers or the public. Engagement totals are participations/contacts, not verified unique individuals across all activities. Workshop records are mainly facilitator summaries rather than full transcripts; independent double-coding and inter-rater reliability are unavailable, so theme-frequency claims are avoided. One administrative report conflicts with the detailed Action-2 record, and a later scenario report contains inconsistent date metadata. Trust was measured with different questions and scales across activities. The developer evaluation has only six respondents, uses self-report, has no counterfactual, and was conducted inside the organization implementing the intervention. Demand characteristics and social desirability are plausible explanations for part of the observed increase. The AR application is an analytic demonstration rather than real-world safety validation. Formal corrective-action verification, sustained role authority, external reuse, and policy influence were incomplete at the cutoff. Finally, researchers were embedded in the intervention, which creates both access and confirmation-bias risk. A stronger next study should independently reproduce the concern-to-control analysis from primary records; compare multiple SMEs; observe actual design reviews over several sprints; code written decisions blind to intervention stage; measure time-to-identify risks and quality of mitigation rationales; standardize user measures across pilots; and test whether red-line authority changes release decisions under real product pressure.

\section{Conclusion}
This study asked not whether responsible-AI principles can be converted into another toolkit, but what makes stakeholder participation consequential for engineering and organizational governance. In one mobility SME, seven participatory workshops and two expert interviews yielded recurring tensions around control, information load, uncertainty, inclusion, privacy, and conditional acceptance. The central intervention was a decision-linked traceability mechanism that required those concerns to receive an organizational disposition and, where accepted, a concrete control or an explicit unresolved status. Two findings sharpen the contribution. First, the developer intervention produced the largest self-reported gains in governance-specific capabilities---red-line escalation and translation of stakeholder input---rather than in ordinary edge-case awareness. Second, organizational evidence remained uneven: governance and developer artifacts were well specified while formal decision authority, external reuse, and policy influence were not yet supported strongly enough for outcome claims. These negative and incomplete results are part of the finding, not noise to be normalized away. We therefore propose three testable claims for future work: participation becomes consequential when interpretation and disposition are traceable to decisions; lightweight governance requires selective depth plus enforceable escalation; and responsible-AI evaluation is more credible when it preserves heterogeneous and missing evidence rather than compressing it into a responsibility score. The next empirical test is longitudinal and comparative: whether these mechanisms survive product pressure, acquire genuine decision authority, and alter observable development and deployment choices across organizations.

\section*{Ethical Considerations Statement}
This internal authoring blueprint reports aggregated, non-identifying project summaries and paired developer self-assessments using anonymous codes. It does not reproduce attributed participant quotations or analyze raw biometric/behavioral records. The source material includes young participants, so only aggregated outcomes are used. The current authoring corpus does not itself establish the exact consent procedure, secondary-publication permission, or institutional ethics-review status required for a final scholarly claim. Human authors must verify those facts before submission and revise this statement accordingly. The study also recognizes the power asymmetry created by organizational control over scenario framing, interpretation, and implementation; traceability makes some decisions inspectable but does not eliminate that asymmetry.

\bibliographystyle{ACM-Reference-Format}
\bibliography{references}

@inproceedings{holstein2019improving,
  author = {Holstein, Kenneth and Wortman Vaughan, Jennifer and Daum\'{e} III, Hal and Dud\'{i}k, Miro and Wallach, Hanna},
  title = {Improving Fairness in Machine Learning Systems: What Do Industry Practitioners Need?},
  booktitle = {Proceedings of the 2019 CHI Conference on Human Factors in Computing Systems},
  year = {2019},
  pages = {1--16},
  doi = {10.1145/3290605.3300830}
}

@inproceedings{madaio2020checklists,
  author = {Madaio, Michael A. and Stark, Luke and Wortman Vaughan, Jennifer and Wallach, Hanna},
  title = {Co-Designing Checklists to Understand Organizational Challenges and Opportunities around Fairness in AI},
  booktitle = {Proceedings of the 2020 CHI Conference on Human Factors in Computing Systems},
  year = {2020},
  pages = {1--14},
  doi = {10.1145/3313831.3376445}
}

@inproceedings{raji2020accountability,
  author = {Raji, Inioluwa Deborah and Smart, Andrew and White, Rebecca N. and Mitchell, Margaret and Gebru, Timnit and Hutchinson, Ben and Smith-Loud, Jamila and Theron, Daniel and Barnes, Parker},
  title = {Closing the AI Accountability Gap: Defining an End-to-End Framework for Internal Algorithmic Auditing},
  booktitle = {Proceedings of the 2020 Conference on Fairness, Accountability, and Transparency},
  year = {2020},
  pages = {33--44},
  doi = {10.1145/3351095.3372873}
}

@article{rakova2021reality,
  author = {Rakova, Bogdana and Yang, Jingying and Cramer, Henriette and Chowdhury, Rumman},
  title = {Where Responsible AI Meets Reality: Practitioner Perspectives on Enablers for Shifting Organizational Practices},
  journal = {Proceedings of the ACM on Human-Computer Interaction},
  volume = {5},
  number = {CSCW1},
  year = {2021},
  pages = {1--23},
  doi = {10.1145/3449081}
}

@inproceedings{wang2023designing,
  author = {Wang, Qiaosi and Madaio, Michael A. and Kane, Shaun K. and Kapania, Shivani and Terry, Michael and Wilcox, Lauren},
  title = {Designing Responsible AI: Adaptations of UX Practice to Meet Responsible AI Challenges},
  booktitle = {Proceedings of the 2023 CHI Conference on Human Factors in Computing Systems},
  year = {2023},
  pages = {1--16},
  doi = {10.1145/3544548.3581278}
}

@inproceedings{delgado2023participatory,
  author = {Delgado, Fernando and Yang, Stephen and Madaio, Michael A. and Yang, Qian},
  title = {The Participatory Turn in AI Design: Theoretical Foundations and the Current State of Practice},
  booktitle = {Proceedings of the 3rd ACM Conference on Equity and Access in Algorithms, Mechanisms, and Optimization},
  year = {2023},
  pages = {1--23},
  doi = {10.1145/3617694.3623261}
}

@article{sloane2020participation,
  author = {Sloane, Mona and Moss, Emanuel and Awomolo, Olaitan and Forlano, Laura},
  title = {Participation Is Not a Design Fix for Machine Learning},
  journal = {arXiv preprint arXiv:2007.02423},
  year = {2020},
  doi = {10.48550/arXiv.2007.02423}
}

@inproceedings{metcalf2021impact,
  author = {Metcalf, Jacob and Moss, Emanuel and Watkins, Elizabeth Anne and Singh, Ranjit and Elish, Madeleine Clare},
  title = {Algorithmic Impact Assessments and Accountability: The Co-Construction of Impacts},
  booktitle = {Proceedings of the 2021 ACM Conference on Fairness, Accountability, and Transparency},
  year = {2021},
  pages = {735--746},
  doi = {10.1145/3442188.3445935}
}

@article{metcalf2019owning,
  author = {Metcalf, Jacob and Moss, Emanuel and boyd, danah},
  title = {Owning Ethics: Corporate Logics, Silicon Valley, and the Institutionalization of Ethics},
  journal = {Social Research: An International Quarterly},
  volume = {86},
  number = {2},
  pages = {449--476},
  year = {2019},
  doi = {10.1353/sor.2019.0022}
}

@article{morley2020what,
  author = {Morley, Jessica and Floridi, Luciano and Kinsey, Libby and Elhalal, Anat},
  title = {From What to How: An Initial Review of Publicly Available AI Ethics Tools, Methods and Research to Translate Principles into Practices},
  journal = {Science and Engineering Ethics},
  volume = {26},
  number = {4},
  pages = {2141--2168},
  year = {2020},
  doi = {10.1007/s11948-019-00165-5}
}

@article{morley2021service,
  author = {Morley, Jessica and Elhalal, Anat and Garcia, Francesca and Kinsey, Libby and M\"{o}kander, Jakob and Floridi, Luciano},
  title = {Ethics as a Service: A Pragmatic Operationalisation of AI Ethics},
  journal = {Minds and Machines},
  volume = {31},
  number = {2},
  pages = {239--256},
  year = {2021},
  doi = {10.1007/s11023-021-09563-w}
}

@article{jobin2019landscape,
  author = {Jobin, Anna and Ienca, Marcello and Vayena, Effy},
  title = {The Global Landscape of AI Ethics Guidelines},
  journal = {Nature Machine Intelligence},
  volume = {1},
  pages = {389--399},
  year = {2019},
  doi = {10.1038/s42256-019-0088-2}
}

@article{hagendorff2020ethics,
  author = {Hagendorff, Thilo},
  title = {The Ethics of AI Ethics: An Evaluation of Guidelines},
  journal = {Minds and Machines},
  volume = {30},
  pages = {99--120},
  year = {2020},
  doi = {10.1007/s11023-020-09517-8}
}

@article{stilgoe2013framework,
  author = {Stilgoe, Jack and Owen, Richard and Macnaghten, Phil},
  title = {Developing a Framework for Responsible Innovation},
  journal = {Research Policy},
  volume = {42},
  number = {9},
  pages = {1568--1580},
  year = {2013},
  doi = {10.1016/j.respol.2013.05.008}
}

@article{owen2012rri,
  author = {Owen, Richard and Macnaghten, Phil and Stilgoe, Jack},
  title = {Responsible Research and Innovation: From Science in Society to Science for Society, with Society},
  journal = {Science and Public Policy},
  volume = {39},
  number = {6},
  pages = {751--760},
  year = {2012},
  doi = {10.1093/scipol/scs093}
}

@article{lee2004trust,
  author = {Lee, John D. and See, Katrina A.},
  title = {Trust in Automation: Designing for Appropriate Reliance},
  journal = {Human Factors},
  volume = {46},
  number = {1},
  pages = {50--80},
  year = {2004},
  doi = {10.1518/hfes.46.1.50_30392}
}

@article{parasuraman1997automation,
  author = {Parasuraman, Raja and Riley, Victor},
  title = {Humans and Automation: Use, Misuse, Disuse, Abuse},
  journal = {Human Factors},
  volume = {39},
  number = {2},
  pages = {230--253},
  year = {1997},
  doi = {10.1518/001872097778543886}
}

@article{endsley2017autonomy,
  author = {Endsley, Mica R.},
  title = {From Here to Autonomy: Lessons Learned from Human--Automation Research},
  journal = {Human Factors},
  volume = {59},
  number = {1},
  pages = {5--27},
  year = {2017},
  doi = {10.1177/0018720816681350}
}

@article{gabbard2019arhud,
  author = {Gabbard, Joseph L. and Fitch, Gregory M. and Kim, Hyungil},
  title = {Assessing Distraction Potential of Augmented Reality Head-Up Displays for Vehicle Drivers},
  journal = {Human Factors},
  volume = {61},
  number = {8},
  pages = {1462--1475},
  year = {2019},
  doi = {10.1177/0018720819844845}
}

@article{ojewale2024audit,
  author = {Ojewale, Victor and Steed, Ryan and Vecchione, Briana and Birhane, Abeba and Raji, Inioluwa Deborah},
  title = {Towards AI Accountability Infrastructure: Gaps and Opportunities in AI Audit Tooling},
  journal = {arXiv preprint arXiv:2402.17861},
  year = {2024},
  doi = {10.48550/arXiv.2402.17861}
}

@misc{euaiact2024,
  author = {{European Parliament and Council of the European Union}},
  title = {Regulation (EU) 2024/1689 Laying Down Harmonised Rules on Artificial Intelligence},
  year = {2024},
  howpublished = {Official Journal of the European Union},
  url = {https://eur-lex.europa.eu/eli/reg/2024/1689/}
}

@misc{gdpr2016,
  author = {{European Parliament and Council of the European Union}},
  title = {Regulation (EU) 2016/679: General Data Protection Regulation},
  year = {2016},
  howpublished = {Official Journal of the European Union},
  url = {https://eur-lex.europa.eu/eli/reg/2016/679/oj}
}

@misc{iso21448,
  author = {{International Organization for Standardization}},
  title = {ISO 21448:2022 Road Vehicles -- Safety of the Intended Functionality},
  year = {2022},
  howpublished = {International Standard},
  url = {https://www.iso.org/standard/77490.html}
}

@misc{nist2023airmf,
  author = {{National Institute of Standards and Technology}},
  title = {Artificial Intelligence Risk Management Framework (AI RMF 1.0)},
  year = {2023},
  doi = {10.6028/NIST.AI.100-1}
}

@inproceedings{mitchell2019modelcards,
  author = {Mitchell, Margaret and Wu, Simone and Zaldivar, Andrew and Barnes, Parker and Vasserman, Lucy and Hutchinson, Ben and Spitzer, Elena and Raji, Inioluwa Deborah and Gebru, Timnit},
  title = {Model Cards for Model Reporting},
  booktitle = {Proceedings of the Conference on Fairness, Accountability, and Transparency},
  year = {2019},
  pages = {220--229},
  doi = {10.1145/3287560.3287596}
}

@article{gebru2021datasheets,
  author = {Gebru, Timnit and Morgenstern, Jamie and Vecchione, Briana and Wortman Vaughan, Jennifer and Wallach, Hanna and Daum\'{e} III, Hal and Crawford, Kate},
  title = {Datasheets for Datasets},
  journal = {Communications of the ACM},
  volume = {64},
  number = {12},
  pages = {86--92},
  year = {2021},
  doi = {10.1145/3458723}
}

@inproceedings{kallina2025stakeholder,
  author = {Kallina, Emma and Bohn\'{e}, Thomas and Singh, Jatinder},
  title = {Stakeholder Participation for Responsible AI Development: Disconnects Between Guidance and Current Practice},
  booktitle = {Proceedings of the 2025 ACM Conference on Fairness, Accountability, and Transparency},
  year = {2025},
  doi = {10.1145/3715275.3732069}
}

@inproceedings{ruster2025gaps,
  author = {Ruster, Lorenn P. and Davis, Jenny L.},
  title = {The Gaps that Never Were: Reconsidering Responsible AI's Principle-Practice Problem},
  booktitle = {Proceedings of the 2025 ACM Conference on Fairness, Accountability, and Transparency},
  year = {2025},
  doi = {10.1145/3715275.3732024}
}

@inproceedings{reuel2025maturity,
  author = {Reuel, Anka and Connolly, Patrick and Jafari Meimandi, Kiana and Tewari, Shekhar and Wiatrak, Jakub and Venkatesh, Dikshita and Kochenderfer, Mykel J.},
  title = {Responsible AI in the Global Context: Maturity Model and Survey},
  booktitle = {Proceedings of the 2025 ACM Conference on Fairness, Accountability, and Transparency},
  year = {2025},
  doi = {10.1145/3715275.3732165}
}

\end{document}